\documentclass[sigconf]{acmart}

\copyrightyear{2027}
\acmYear{2027}
\setcopyright{cc}
\setcctype{by}
\acmConference[WSDM 2027]{Proceedings of the Twentieth ACM International
  Conference on Web Search and Data Mining}{February 15--19, 2027}{Hong Kong, Hong Kong.}
\acmBooktitle{Proceedings of the Twentieth ACM International Conference on Web
  Search and Data Mining (WSDM 2027), February 15--19, 2027, Hong Kong, Hong Kong}
\acmISBN{979-8-4007-3117-4/2027/02}
\acmDOI{10.1145/3862322.3863854}
\usepackage{booktabs}
\usepackage{array}
\usepackage{amsmath}
\usepackage{enumitem}
\usepackage{multirow}
\usepackage{graphicx}
\usepackage{booktabs}
\setlist{leftmargin=1.2em,itemsep=1pt,topsep=2pt}
\newcommand{\artifactlink}{\footnote{The engine, every experimental
harness, all result files, and the script that re-derives each numeric
claim in this paper from them are at
\url{https://github.com/graphuofm/bruce/tree/wsdm27}.}}

\newlist{contriblist}{itemize}{1}
\setlist[contriblist]{label={},leftmargin=0pt,itemsep=2pt,topsep=3pt,
                   parsep=0pt,labelsep=0pt}
\newcommand{\sqlPgNaive}{49}

\newcommand{\sqlPgGuard}{515}
\newcommand{\sqlPgNaiveOk}{25}
\newcommand{\sqlPgShiftOk}{5}
\newcommand{\sqlDuckNaive}{7}
\newcommand{\sqlDuckShift}{17}
\newcommand{\sqlFused}{2}
\newcommand{\sqlRows}{232{,}828}

\newcommand{\eps}{\varepsilon}

\begin{document}

\title{Beyond Global Top-$k$: Certified Soft Aggregation over Semantic Facets}

\author{Jiacheng Ding}
\orcid{0009-0004-6960-6032}
\affiliation{%
  \institution{University of Memphis}
  \city{Memphis}
  \state{Tennessee}
  \country{USA}}
\email{jding2@memphis.edu}

\author{Xiaofei Zhang}
\authornote{Corresponding author.}
\orcid{0000-0002-5605-6295}
\affiliation{%
  \institution{University of Memphis}
  \city{Memphis}
  \state{Tennessee}
  \country{USA}}
\email{xiaofei.zhang@memphis.edu}

\renewcommand{\shortauthors}{Jiacheng Ding and Xiaofei Zhang}

\begin{abstract}
Web applications increasingly ask aggregate questions of semantically
retrieved content: the average rating over reviews similar to a
concept, by category. The standard pipeline answers these with one
global top-$k$ retrieval followed by application-side aggregation. A global ranked list is a poor physical plan for this
query shape, guaranteeing neither facet coverage nor bounded omitted
weight: on a 1.35M-review catalogue with 33 categories, a top-100
retrieval answers ten, a shortfall caused by semantic concentration
rather than by budget. Retrieving per facet repairs
coverage, and we evaluate it as the strongest counter-design; it still
reports no bound.

We therefore treat grouped relevance-weighted aggregation as a database
operator. Its semantics are a per-group Nadaraya--Watson estimator with
a softmax kernel; its evaluation specialises the max-shifted online
softmax accumulator to relational grouping under exact predicates. We
contribute (i) an overflow-safe mergeable execution whose per-facet
state is 40 bytes, against SQL that fails differently in
two engines: PostgreSQL aborts on overflow in the naive form and on
\emph{underflow} in the textbook max-shifted form, so only an
explicitly guarded rewrite completes; (ii) a maintenance contract in which insertion and non-anchor deletion are constant-time state
updates, four to five orders of magnitude cheaper than recomputation,
while deleting a facet's anchor costs one pass over that facet; and (iii) a deterministic
per-facet error bound, proportional to the omitted weight and to the
group's own value range, with a plan that proposes a truncation from a
sketch, verifies it against the true omitted mass, and repairs any
facet that misses. Measured through the engine on three corpora, every
delivered answer met its declared budget. In a row-count analysis that
assumes a score-ordered per-facet candidate generator, the same bound
evaluated before the scan certifies while reading 0.6--9.3\% of the
admitted rows.

\end{abstract}


\maketitle
\hypersetup{pdfauthor={Jiacheng Ding, Xiaofei Zhang},
  pdfkeywords={semantic search, vector search, vector databases, faceted
  search, grouped retrieval, aggregation, softmax aggregation, kernel
  regression, retrieval-augmented generation, error bounds, incremental
  view maintenance}}

\section{Introduction}\label{sec:intro}

Search engines are increasingly asked for summaries rather than lists.
A shopping site wants the average rating of reviews \emph{about battery
life}, broken down by product category; a community platform wants the
mean helpfulness of answers \emph{close to a question}, per topic. Each
is an aggregate over a set that retrieval defines: the items relevant to
a query, grouped by a facet, summarised by a number.

The standard way to answer such a question is to issue one global
top-$k$ retrieval for the query and aggregate whatever comes back. We
show that a single ranked list is a poor physical plan for this query
shape, for two reasons that a larger $k$ does not cheaply repair, and
we then examine the plan that repairs the first of them.

\textbf{It loses whole facets.} Retrieving the 100 most similar items
from a catalogue of 1.35M admitted reviews produces an answer for ten
of its 33 product categories; the rest are simply absent, with no
indication that they are missing. On a 150-facet community corpus the
same budget answers twelve (\S\ref{sec:eval}).

\textbf{The loss is caused by concentration, not by budget.} Items
semantically similar to a query tend to belong to the same few facets,
so a ranked list looks in far fewer places than its budget allows. A
\emph{uniform random} draw of the same 100 items would cover 91\% of the
categories where similarity retrieval covers 30\% (\S\ref{sec:eval}).

\textbf{Retrieving per facet repairs coverage, but not the residual.}
The natural fix is to spend the same budget \emph{within} each facet:
take the $b \approx k/G$ best-scoring items of every facet, which
deployed vector stores expose as grouped retrieval. We evaluate it as
the strongest counter-design to our own thesis, and it is strong: at an
equal total budget it answers every facet and, from a thousand
candidates upward, is also the more accurate of the two
(\S\ref{sec:eval}). What it does not report is how much weight it
omitted, so its number still carries no error bar; on one corpus its
worst facet was off by 0.62 on a five-point scale with nothing in the
method saying so.

That residual is why we look at the aggregate rather than at the
retrieval in front of it. We treat \emph{grouped relevance-weighted
aggregation} as one operation: every item admitted by the query's exact
predicates contributes to its facet's aggregate, weighted by relevance,
with a temperature controlling how sharply weight concentrates on the
best matches. The estimator is mature (per group, Nadaraya--Watson
kernel regression~\cite{nadaraya1964,watson1964} evaluated with the
online softmax
accumulator~\cite{milakov2018onlinesoftmax,dao2022flashattention});
what planning for the aggregate buys is a state small enough to maintain
under deletion and a residual small enough to certify.

\paragraph{Contributions.}
\begin{contriblist}
\item \textbf{Semantics.} We characterise grouped
  relevance-weighted aggregation as a relational form of kernel
  regression and show why a global ranked list guarantees neither
  facet coverage nor bounded tail mass: on three corpora it answers
  2--18\% of facets at $k=10$, and its facet ranking agrees with the
  exact answer's top facet for as few as 6\% of queries
  (\S\ref{sec:problem}, \S\ref{sec:eval}).
\item \textbf{The counter-design, measured.} Per-facet top-$b$ at
  equal total budget attains full coverage and beats the global list
  on accuracy at $k\ge 1000$, which narrows our claim: it is the
  \emph{global} ranked list, not truncation as such, that fails here.
  It still reports no bound (\S\ref{sec:eval}).
\item \textbf{Stable, maintainable execution.} We specialise the
  max-shifted softmax accumulator to relational grouping under exact
  predicates, with exact insertion and deletion including invalidation
  of a facet's anchor: 40 bytes per facet keep a 1.35M-item answer
  fresh, an edit costing the state 0.13\,\textmu s against 67\,ms to
  recompute, and 10{,}000 updates leave it within $2\times10^{-14}$. Against SQL the textbook
  max-shift is not sufficient, because PostgreSQL's \texttt{float8}
  \texttt{exp} raises on underflow as well as overflow
  (\S\ref{sec:operator}--\S\ref{sec:maintenance}, \S\ref{sec:eval}).
\item \textbf{Error-aware truncation, and what it costs.} We derive the
  deterministic per-facet bound $\delta_g(v_{\max}-v_{\min})$ and
  certify it from each group's own value range; execution proposes a
  truncation from a sketch, verifies it against the true omitted mass,
  and repairs any facet that misses. We report the price from the
  engine's own execution trace: decline rate,
  repaired facets, $k_{\text{plan}}/k_{\text{oracle}}$, and bound slack
  (\S\ref{sec:planner}, \S\ref{sec:eval}).
\end{contriblist}

\section{Retrieval-Augmented Aggregation}\label{sec:problem}

\subsection{The query shape}
The questions in \S\ref{sec:intro} share a form. A corpus holds items;
each item carries a facet label $g_i$ (category, topic, community), a
numeric attribute $v_i$ (rating, score, engagement), and content from
which an embedding $k_i$ is derived. A query supplies exact predicates
and a query embedding $x$. The answer is one number per facet: the
mean of $v$ over the items in that facet, weighted by how relevant
each item is to $x$.

Three parameters fix an instance: a \emph{mask} $M$, the rows surviving
the query's exact predicates; a \emph{score} $s(x,k_i)$; and a
\emph{temperature} $\eps$ saying how sharply weight concentrates on the
best-scoring items:
\begin{equation}
F_{M,s,\eps}(x)\big|_g \;=\;
\frac{\sum_{i \in M,\, g_i = g} e^{\,s(x,k_i)/\eps}\, v_i}
     {\sum_{i \in M,\, g_i = g} e^{\,s(x,k_i)/\eps}} .
\label{eq:raa}
\end{equation}
Read per group this is a Nadaraya--Watson kernel regression
estimator~\cite{nadaraya1964,watson1964} whose kernel is the softmax of
the similarity, and for a dot-product score the scalar-value form of
softmax attention. We take it as the semantics, not as a contribution.

As $\eps$ grows the weights flatten toward the facet's unweighted mean;
as it shrinks they concentrate on the best matches. The temperature is
declared by the query because it is part of what the query means: a
question about reviews \emph{about battery life} is a different
question when only reviews squarely on the topic count than when
everything counts a little.

This is one semantics among several. An application that asks for ``the
average rating among the 100 most relevant reviews'' has hard-support
semantics, and top-100 followed by aggregation is exactly what it
means. Our claim is narrower: \emph{when the intended answer is a
continuous relevance-weighted aggregate over every admitted item,
truncating a global ranked list is not a controlled approximation of
it, because neither the facets it drops nor the weight it omits is
bounded.}

\subsection{What a global ranked list omits}\label{sec:notapprox}
The deployed plan retrieves the $k$ highest-scoring admitted items
\emph{across the whole corpus} and aggregates those. Written against
Equation~\eqref{eq:raa}, it replaces the sum over
$\{i \in M : g_i = g\}$ with a sum over
$\{i \in \mathrm{top}_k : g_i = g\}$. Three consequences follow, and
none of them is bounded by $k$ alone.

\emph{Facets can vanish.} If no item of facet $g$ is among the top
$k$, the answer contains no entry for $g$ at all. This is not a
numerical error that shrinks as $k$ grows; it is a missing row. A
consumer of the result cannot distinguish ``this facet has no relevant
items'' from ``this facet was not retrieved''.

\emph{The residual is not bounded by anything the retrieval reports.}
For a facet that does appear, the
omitted items carry weight $\delta_g$, the share of that facet's total
weight lying outside the top $k$. Nothing in a top-$k$ retrieval
reports $\delta_g$, and without it the error in the reported mean
cannot be bounded: the omitted items may carry values arbitrarily far
from those retained. A system that returns the truncated mean and no
$\delta_g$ has returned a number with no error bar and no way to
compute one.

\emph{Concentration, not budget, drives the loss.} If the $k$ retrieved items were drawn uniformly at random from the
admitted set, a facet holding $n_g$ of the $N$ admitted items would be
covered with probability $1-(1-n_g/N)^k$, giving an expected coverage
that depends only on the facet size distribution and on $k$: a pure
budget model with no semantics in it. Measured against that reference
(\S\ref{sec:eval}), similarity retrieval covers far fewer facets than
a random draw of identical size, because items similar to a query
cluster into few facets. The gap between the two is the part of the
failure that spending more on retrieval does not efficiently buy back.

\subsection{The plan that fixes coverage}\label{sec:perfacet}
Only the first of these is specific to the list being \emph{global}.
Spending the same total budget within each facet ($b \approx k/G$
items, or an allocation proportional to facet size) makes it vanish
whenever the budget can reach every facet, that is for $k \ge G$; and deployed vector stores expose exactly this as grouped
retrieval, so it is a realistic plan and the strongest opponent in this
paper. We measure it in \S\ref{sec:eval} at equal total budget.

The other two consequences survive it. A per-facet truncation still
reports a mean over a prefix of its facet with no statement of the
weight below the cut, so nothing it returns bounds that residual; and
it still needs its facets ordered by score, which is either $G$ index
probes or the same full pass the exact answer needs.

A correct answer therefore needs every admitted item to contribute or
its omission to be bounded, every facet to appear, and the answer to
survive updates: \S\ref{sec:operator}--\S\ref{sec:planner} take these
in turn.

\section{Computing the Answer Once}\label{sec:operator}

Equation~\eqref{eq:raa} is a weighted mean, so its exact answer is one
pass; how that pass is organised decides the next two sections.

\subsection{Three numbers per facet}
Written directly, Equation~\eqref{eq:raa} overflows. Scores are
divided by a temperature before exponentiation, so at the sharp
settings that make retrieval selective the exponent leaves double
precision, which saturates just above $709.78$: at $\eps=10^{-3}$ any
score above $0.710$ suffices. Systems that offer this computation in a
query language inherit the problem. Expressed as ordinary SQL over a
vector extension at $\eps=10^{-3}$, PostgreSQL aborts the query with a
floating-point overflow, and DuckDB saturates to infinity so that the
ratio of the two sums becomes NaN (\S\ref{sec:eval}).

The standard remedy is to subtract a per-group anchor before
exponentiating, which is the max-shifted \emph{online softmax}
accumulator~\cite{milakov2018onlinesoftmax} that
FlashAttention~\cite{dao2022flashattention} makes blockwise. We keep,
for each facet, an anchor $m_g$ that upper bounds the scores seen, and
the two anchored sums
\begin{equation}
\mathit{num}_g = \!\!\sum_{i \in M,\, g_i=g}\!\! e^{(s_i - m_g)/\eps} v_i,
\qquad
\mathit{den}_g = \!\!\sum_{i \in M,\, g_i=g}\!\! e^{(s_i - m_g)/\eps},
\label{eq:state}
\end{equation}
from which the answer for facet $g$ is $\mathit{num}_g/\mathit{den}_g$.
No exponent exceeds zero, so nothing overflows at any temperature, and
the state is three numbers per facet, independent of how many items the
facet holds. The specialisation to relational grouping is the part that
matters here: one anchor per group rather than one per block, driven by
a dictionary-encoded group column, under exact predicates that decide
which rows exist at all.

Overflow safety is not the whole of finite-precision behaviour, and we
do not claim exactness in floating point: terms far below a facet's
anchor underflow to zero, so at very sharp temperatures the state sums
the numerically resolvable items rather than all of them. The anchor
keeps the denominator non-zero, so the computation is stable, and we
report measured agreement with a double-precision reference
($10^{-14}$ in double, $10^{-7}$ in single) rather than assert
exactness. A SQL rewrite must confront the same behaviour, and
\S\ref{sec:eval} shows that the textbook max-shift does not confront it
in PostgreSQL.

\subsection{Why the form matters more than the arithmetic}
That the state is small is convenient. That it \emph{combines} is what
the rest of the paper rests on. Two partial states over disjoint sets
of items can be merged into the state of their union by re-anchoring
to the larger anchor and adding, which means the pass may be split
across threads or machines, may consume items in any order, and (the
property \S\ref{sec:maintenance} uses) may absorb one more item at
a time.

Order independence holds exactly in real arithmetic. In floating point
the fold is not associative, so we state the operational version:
across the temperature range and over property-tested permutations of
the input, results agree to $10^{-12}$, and we report measured error
rather than claiming bitwise equality.

Mergeability decides whether an aggregate can be distributed,
streamed, or maintained. The contrast with a ranked list is narrower
than it is sometimes put: local top-$k$ lists over disjoint partitions
\emph{do} merge into the global top-$k$ under a common score function.
What they do not do is any of the three things the rest of this paper
needs. A top-$k$ list is not invertible, so removing a retained item
needs state the list does not carry; it does not preserve per-facet
mass, so it cannot say which facets it under-covers; and it does not
expose the omitted per-facet weight, which \S\ref{sec:planner} turns
into a bound.

The pass reads the key column, so its cost is set by bytes scanned;
single-precision keys with double accumulation halve it at $10^{-7}$
relative error (\S\ref{sec:eval}).
\section{Keeping the Answer Fresh}\label{sec:maintenance}

Corpora move: reviews arrive, posts are edited, moderation removes
content, and regulation obliges an operator to delete a user's
contributions on request. A retrieval system answers by re-indexing and
recomputing, because ranked retrieval has no aggregate to survive an
update.

The state in Equation~\eqref{eq:state} does have one, and it is
additive. Adding an item folds one term into $(\mathit{num}_g,
\mathit{den}_g)$; removing it subtracts the same term; the answer after
the edit is the state's ratio, without revisiting the facet's other
items.

\subsection{Update complexity by case}
Three cases cost different amounts, and a single figure for
``deletion'' would hide the one that is expensive. Throughout, $d$ is
the embedding dimensionality and $n_g$ the number of admitted rows in
facet $g$.

\emph{Insertion} is $O(d)$: score the new item, fold it in. If its
score exceeds the facet's anchor, the anchor rises and the two sums
are rescaled by a single factor, which is still $O(d)$.

\emph{Deleting an ordinary item} is $O(d)$: subtract its term.

\emph{Deleting the item that holds the anchor} is $O(n_g d)$. The three
scalars record that some item attained $m_g$, not which item, nor what
the next-largest score is, so recovering a valid anchor requires one
pass over that facet's surviving items. The cost is proportional to the
facet, not to the corpus, and it is paid only by deletions that touch
the anchor. We measure all three cases separately (\S\ref{sec:eval}).

\emph{The remaining cases} reduce to these two. A change to an item's
value, embedding, or facet label is a deletion of the old tuple
followed by an insertion of the new one, which requires the delete
stream to carry the old embedding and value rather than an identifier
alone; a row entering or leaving the predicate mask is likewise an
insertion or a deletion. An item in several facets (our corpora use one
label per item, Table~\ref{tab:corpora}) is one row per membership: the
state, the anchor counter and the bound apply per facet unchanged,
while an edit's work and $n_g$ grow with the item's membership count.
Deleting the last row of a facet drives
$\mathit{den}_g$ to zero, and the facet is reported as having no
admitted items rather than as a division by zero. NaN scores and values
are the engine's NULL encoding and are skipped.

\emph{Anchor detection and ties} need one number the three scalars do
not carry. On a deletion the engine rescores the departing row and
compares with $m_g$, but equality does not by itself force a rescan,
since two rows can attain the anchor and removing one leaves it valid.
We keep a multiplicity counter alongside the anchor and re-anchor only
when it falls to zero. The maintained state per facet is therefore the
three numerical accumulators of Equation~\eqref{eq:state} as
\texttt{float64}, 24 bytes, plus two 8-byte counters, the facet's live
row count and the anchor multiplicity: 40 bytes in total, which is what
we report throughout. Because the state is never recomputed, we test
exactness under long randomised edit streams (\S\ref{sec:eval}).

\subsection{What this does and does not buy}
A maintained state answers the query it was built for, so this is the
economics of a materialised
view~\cite{ahmad2012dbtoaster,mcsherry2013differential}: worth keeping
when a query is asked repeatedly of a changing corpus. Standing queries
of this kind are common in the web setting, and it is these that pay
for the state.

What scales is their number, not the size of any one state. With $Q$
maintained query embeddings an inserted or deleted row must be scored
against all of them, so per-edit work is $O(Qd)$ and the payload is $Q$
times 40 bytes per facet; \S\ref{sec:eval} reports the break-even
as a function of $Q$ rather than at $Q=1$ alone. These are
aggregate-state costs given a row that already has an embedding: they
exclude encoding new text, writing the base relation, and maintaining a
vector index, none of which this operator changes.
\section{Approximating with a Guarantee}\label{sec:planner}

Retrieval is routinely approximate, and the field reports the trade as
an aggregate quality measure over a benchmark. What that does not
provide is a statement about \emph{this} query. For an aggregate the
gap is sharper than for a ranking: a ranking that misses a relevant
document is degraded, whereas an aggregate computed over the wrong
subset is simply a different number, and \S\ref{sec:notapprox} showed
nothing the retrieval returns bounds the discrepancy. A value domain
always admits the trivial bound $v_{\max}-v_{\min}$; what a ranked
list withholds is the omitted mass that would make a bound useful.

\subsection{The declared budget}
The query supplies an absolute error budget $\beta$: how far the
reported facet mean may lie from the exact one, in the value's own
units. Like the temperature it is a \emph{semantic} parameter, not a
knob for the system to tune. Because the units differ across domains
(five-point ratings against community scores spanning thousands) we
declare $\beta$ in the experiments as a fraction of the admitted value
range and report it absolutely. Both parameters read directly: two
items whose scores differ by $\Delta$ are weighted $e^{\Delta/\eps}$
apart, so at $\eps=0.02$ a cosine gap of $0.1$ is a factor of $148$,
and $\beta=0.05$ on a five-point scale is the precision of a displayed
rating. The effective sample size $1/\sum_i p_i^2$ of a facet's
weights, one more sum in the same pass, tells a user how many items an
answer rests on at the chosen $\eps$ (\S\ref{sec:errorbars}).

Fix a facet $g$ and a truncation that retains a set $R$ of its rows and
omits the rest, $O$. Write $W_R$ and $W_O$ for the softmax weight of
each part, $\mu_R$ and $\mu_O$ for the corresponding weighted means,
and
\[
\delta_g \;=\; \frac{W_O}{W_R + W_O}
\]
for the share of the facet's weight that was omitted. The exact answer
is the convex combination $F_g = (1-\delta_g)\mu_R + \delta_g \mu_O$,
and the truncated answer is $\widehat{F}_g = \mu_R$, so
\begin{equation}
\big|\widehat{F}_g - F_g\big| \;=\; \delta_g\,\big|\mu_R - \mu_O\big|
\;\le\; \delta_g\,(v_{\max} - v_{\min}) ,
\label{eq:bound}
\end{equation}
because $\mu_R$ and $\mu_O$ are both convex combinations of values
drawn from $[v_{\min}, v_{\max}]$. A truncation is admissible when this
is within $\beta$.

Equation~\eqref{eq:bound} is tight, attained when the retained rows sit
at one end of the range and the omitted rows at the other, so it cannot
be improved without knowing more about the omitted values than their
range. Which range matters in practice: planning must use the value
column's, not having seen the groups, while execution can use each
group's \emph{own} observed range, which costs nothing because the pass
visits every row of the group anyway and is far narrower on a skewed
corpus. On our community corpus the median per-facet range is $86.5$
against a column range of $8902$.

\subsection{Propose, verify, repair}\label{sec:pvr}
The bound is a statement about a quantity the system does not know
before it looks. Three mechanisms, with different guarantees, turn it
into one the system can keep.

\emph{Proposal.} The planner scores a fixed 1024-row uniform sketch of
the key column against the query, walks the sketch's mass curve, and
scales the first index whose omitted mass certifies $\beta$ into a
candidate $k$. This is an estimate and we do not call it a certificate:
a bounded uniform sample under-resolves an extreme-value tail, and when
the whole budget is met inside fewer than eight sample points the
estimator reports that it cannot resolve the answer and the planner
falls back to the exact plan. Planning costs under $0.3$\,ms against a
pass of $44$--$190$\,ms (\S\ref{sec:eval}).

\emph{Verification.} The scores are computed during the pass regardless,
so the true $\delta_g$ of every facet is known exactly once the pass is
done, and Equation~\eqref{eq:bound} is evaluated on it rather than on
an estimate. This is where the guarantee comes from.

\emph{Repair.} Any facet whose verified bound exceeds $\beta$ is
re-folded over all of its admitted rows. The division of labour is
worth stating plainly: the sketch improves efficiency when it predicts
well, and correctness never depends on it. The delivered answer therefore
satisfies the declared budget and contains every facet that has
admitted items, and \S\ref{sec:eval} reports how often repair is
invoked rather than treating it as an exception.

\subsection{What the guarantee costs, and what it saves}
Evaluated after a full pass the bound is a correctness result: the scan
has already scored every admitted row, so truncation saves the
accumulation and not the scan. We measure that regime completely, in
how often the planner declines, how many facets execution repairs, how
far the proposed $k$ sits from the smallest that would have sufficed,
and how much slack Equation~\eqref{eq:bound} carries
(\S\ref{sec:eval}).

The same bound also pays before the scan rather than after it, which
is where the saving is. Let a candidate generator return each facet's
rows in score order with a threshold $\tau_g$ on everything it withheld.
Anchored at $m_g$, every unread row then weighs at most
$e^{(\tau_g - m_g)/\eps}$, so facet $g$'s omitted mass is at most
$(n_g - r_g)\,e^{(\tau_g - m_g)/\eps}$ with
$n_g$ taken from the group statistics: a bound computed \emph{before}
the tail is read, which turns Equation~\eqref{eq:bound} from a
post-hoc check into an early-stopping condition. This is the threshold
argument of TA/NRA~\cite{fagin2003optimal} with a different objective:
there no unseen object may enter a top-$k$ under a monotone score
aggregation, here every unseen row contributes and the stopping rule
bounds their total weight. The range in Equation~\eqref{eq:bound} must
then also be known without reading the tail: either the column's, or a
per-facet $(v_{\min}, v_{\max})$ kept with $n_g$ as group statistics
(16 bytes per facet, still a valid bound after deletions until they are
re-collected). Per-facet retrieval supplies $\tau_g$, and
\S\ref{sec:eval} measures what the resulting plan reads under each range.

\section{Implementation}\label{sec:impl}

The operator is implemented as a query layer over columnar
storage:\artifactlink{}
a Rust kernel with a Python surface, taking SQL in which the aggregate
is an ordinary function, \texttt{SOFTAVG(value, SIM(key, :q), eps)},
with
an optional fourth argument declaring the error budget of
\S\ref{sec:planner}. The exact predicates of the query are pushed below
the aggregate, so filtered items are never scored, and the facet column
is dictionary-encoded at load so grouping is an array index rather than
a string comparison.

The planner enumerates the alternatives of the preceding sections (a
single exact pass, a read from a maintained state, and a certified
truncation), prices them with a bandwidth-based cost model, and reports
each candidate with the reason it was accepted or rejected. A truncation
is enumerated only when the query declares a budget, and is rejected
when the sketch cannot resolve it (\S\ref{sec:pvr}). Executing one
also returns its trace: per facet the retained $k_g$, the true
$\delta_g$, the observed range, the bound, and whether it was repaired.
The write path accounts separately for the time spent updating
maintained state. Every number in RQ3 and RQ4 is read from these two
sources, so the system evaluated is the one described here.

Because the operator is an ordinary aggregate over a scan, it also runs
inside a relational engine: we implement it as a PostgreSQL extension
whose transition, combine and final functions are the state and merge
of Equation~\eqref{eq:state}, which makes it parallel-safe.
\section{Experiments}\label{sec:eval}

\subsection{Setup}
\textbf{Corpora.} Three (Table~\ref{tab:corpora}), chosen so a finding
must survive a change of domain, of scale, and of how many facets
exist. Facet sizes are heavily skewed in all three, which is the
condition under which a facet is easy to lose: a site holding 36 of
StackExchange's 500K admitted questions is one a fixed-size retrieval
has little chance of reaching. Each corpus carries one numeric
predicate, the same for every query on it, chosen to be an ordinary
recency or quality filter rather than to be selective; \S\ref{sec:cost}
sweeps selectivity separately, since a filtered index depends on it.

\begin{table}[tb]
\caption{Corpora. \emph{Admitted} is the number of items surviving the
query's exact predicate. Amazon Reviews: facet = product category, value = star rating; StackExchange: facet = site, value = answer score; IMDb: facet = primary genre, value = user rating; predicates are review year $\ge$ 2015 (Amazon), question score $\ge$ 3 (StackExchange), release year $\ge$ 2000 (IMDb). Every
item carries one facet label: an IMDb title takes its primary genre, and
the 84{,}135 admitted titles recording no genre form their own
facet (IMDb's largest).}
\label{tab:corpora}
\small
\setlength{\tabcolsep}{4pt}
\begin{tabular}{lrrrrr}
\toprule
& & & & \multicolumn{2}{c}{facet size} \\
\cmidrule(lr){5-6}
corpus & items & admitted & facets & smallest & largest \\
\midrule
Amazon Reviews & 1.52M & 1.35M (89\%) & 33 & 3{,}244 & 49{,}988 \\
StackExchange & 1.20M & 0.50M (42\%) & 150 & 36 & 34{,}775 \\
IMDb & 0.46M & 0.23M (51\%) & 28 & 92 & 84{,}135 \\
\bottomrule
\end{tabular}
\end{table}

\textbf{Query workloads.} 200 queries per corpus. The default workload
is drawn from the corpus itself: the opening sentence of an item, 4--20
words, deduplicated, fixed seed. A query's own source item stays in the
corpus, so every query has one very close match; \S\ref{sec:robust}
reports the effect of removing it, and repeats the Amazon study with
200 \emph{real} user search queries from a public product-search
benchmark collected independently of this work.

\textbf{Encoders.} MiniLM-L6-v2 (384-d) throughout, with the coverage
study and the baseline comparison repeated under MPNet-base-v2 (768-d),
a different architecture and dimensionality (\S\ref{sec:robust}).

\textbf{Score.} $s(x,k_i)$ is the inner product of $L_2$-normalised
embeddings, so it is cosine similarity in $[-1,1]$ and the temperature
is comparable across queries on one encoder but not across encoders
whose score distributions differ.

\textbf{Metrics.} For a query, let $F$ be the exact answer of
Equation~\eqref{eq:raa} and $\widehat{F}$ a method's answer.
\emph{Coverage} is the fraction of facets present in $F$ that also
appear in $\widehat{F}$; a method that returns no entry for a facet is
not credited with an error there, it is credited with a miss.
\emph{Conditional MAE} is the mean absolute difference over facets both
answers contain. It is conditional in a way that flatters a method
which drops its hard facets, so we never report it without coverage,
and we also report the \emph{worst facet}, the largest absolute
difference over the facets a method answered, which is the quantity a
bound has to cover.
\emph{Top-facet agreement} asks whether the method's highest-valued
facet is the exact answer's, restricted to queries where the exact
answer separates its winner from the runner-up by more than 0.05 in
the value's own units, so that ties are not counted as failures. We
also report Spearman correlation between the exact and returned facet
orderings, with unanswered facets ranked last, since that is what a
consumer of the result would see.

\textbf{Environment.} One node: Intel Core i9-13900K (24 cores, 8
performance and 16 efficient, 32 threads), 64\,GB RAM, NVIDIA RTX A5000
(used only to compute embeddings, never to time the operator), Ubuntu
22.04. Rust 1.95, Python 3.10.12, NumPy 2.2.6, PyTorch 2.7.1,
DuckDB 1.5.3, PostgreSQL 18.4 with pgvector 0.8.3. The exact
environment and the machine conditions observed at each timing are
recorded in the artefacts alongside the results they produced.

\textbf{Protocol.} All numbers come from result files produced by the
committed harnesses. Latencies are medians over repeated
\emph{independent} runs, each in its own process with a settling
interval and a discarded warm-up, on an otherwise idle machine; a guard
refuses to record a timing when CPU or GPU use exceeds a threshold. Correctness is checked against a
double-precision max-anchored reference on every run, so a latency is
never reported for a wrong answer.

\subsection{RQ0: is the retrieval signal sound?}
A weak retriever would concentrate for uninteresting reasons, so we
check it first. Ranking judged products by embedding similarity on a
public product-search benchmark with human relevance labels gives
nDCG@10 of 0.739 (MiniLM) and 0.733 (MPNet), re-ranking each query's
judged set: not leaderboard figures, but a sound signal.

\begin{figure}[t]
  \centering
  \includegraphics[width=\columnwidth]{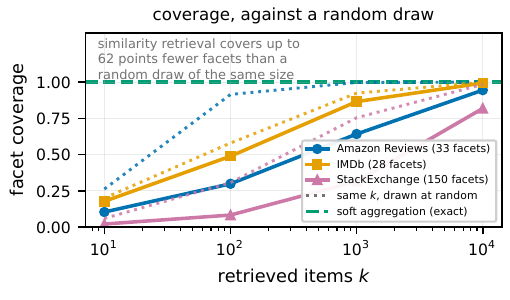}
  \Description{Line chart of facet coverage against the retrieval budget k
  on a logarithmic axis, for Amazon, IMDb and StackExchange. Each corpus has
  a solid line for similarity retrieval and a dotted line for a uniform random
  draw of the same size. The solid lines lie well below the dotted lines and
  approach full coverage only at large k.}
  \caption{A global ranked list does not answer the aggregation query.
  Facet coverage against $k$, with the coverage a uniform random draw
  of the same size would achieve (dotted): the vertical gap is what
  concentration costs, and it is not explained by the size of the
  retrieval budget.}
  \label{fig:coverage}
\end{figure}
\subsection{RQ1: what does a global ranked list return?}
Figure~\ref{fig:coverage} reports facet coverage against $k$.
Retrieving 100 items answers 30\% of Amazon's categories, 49\% of
IMDb's genres and 8\% of StackExchange's sites. Even $k=10{,}000$,
0.74\% of Amazon's 1.35M admitted rows, leaves 6\% of categories
unanswered; coverage does rise with $k$, but reaching completeness
means reading a large fraction of the corpus, at which point the
efficiency argument for truncating is gone.

The downstream consequence is larger than coverage suggests. Asked
which facet has the highest weighted mean, the global list agrees with
the exact answer on as few as 6\% of Amazon queries and 10\% of
StackExchange's, over the 121, 200 and 182 of 200 queries per corpus
whose exact winner leads by more than $0.05$; the rest are excluded
rather than scored as failures. Three explanations that would make this
an artefact (the query construction, each query's own source item, and
the encoder) are tested in \S\ref{sec:robust}.

\emph{Why the facets are lost.} A uniform random draw of the same $k$
items would cover 91\% of Amazon's categories where similarity
retrieval covers 30\%, a gap of 62 percentage points: similar items
concentrate into few facets.

\begin{table}[tb]
\caption{At one total candidate budget ($k=1000$): coverage, conditional
MAE over the facets a method answered, and that method's \emph{worst}
facet. Lowest MAE on all 3 corpora: per-facet top-$b$ at the sharp
setting, stratified sample at the diffuse one. No truncation reports its own
worst facet. Differences shown are significant (paired
Wilcoxon, Holm-corrected, $p<10^{-3}$, $n=200$); at intermediate
temperatures the methods cross over and 2 accuracy comparisons
become indistinguishable.}
\label{tab:baselines}
\footnotesize
\setlength{\tabcolsep}{2pt}
\renewcommand{\arraystretch}{0.92}
\begin{tabular}{llcccccc}
\toprule
& & \multicolumn{3}{c}{sharp ($\eps=0.02$)}
  & \multicolumn{3}{c}{diffuse ($\eps=0.5$)} \\
\cmidrule(lr){3-5} \cmidrule(lr){6-8}
corpus & method & cov.\,\% & MAE & worst & cov.\,\% & MAE & worst \\
\midrule
\multirow{4}{*}{IMDb} & global top-$k$ & 87 & 0.10 & 0.82 & 87 & 0.57 & 2.31 \\
 & per-facet top-$b$ & 100 & 0.01 & 0.09 & 100 & 0.27 & 0.86 \\
 & uniform sample & 92 & 1.40 & 4.19 & 92 & 0.50 & 2.30 \\
 & stratified sample & 100 & 1.22 & 3.98 & 100 & 0.21 & 0.63 \\
\midrule
\multirow{4}{*}{StackExchange} & global top-$k$ & 32 & 1.24 & 16.83 & 32 & 5.14 & 46.06 \\
 & per-facet top-$b$ & 100 & 1.02 & 20.12 & 100 & 3.48 & 66.53 \\
 & uniform sample & 76 & 6.70 & 111.85 & 76 & 3.79 & 47.66 \\
 & stratified sample & 100 & 6.13 & 124.75 & 100 & 3.24 & 60.42 \\
\midrule
\multirow{4}{*}{Amazon} & global top-$k$ & 64 & 0.09 & 0.63 & 64 & 0.57 & 1.70 \\
 & per-facet top-$b$ & 100 & 0.03 & 0.17 & 100 & 0.41 & 0.97 \\
 & uniform sample & 100 & 0.67 & 2.83 & 100 & 0.20 & 1.01 \\
 & stratified sample & 100 & 0.69 & 2.91 & 100 & 0.17 & 0.51 \\
\bottomrule
\end{tabular}
\end{table}

\emph{The alternatives at the same budget.} Table~\ref{tab:baselines}
compares, at one retrieval budget, the global list against uniform
sampling, stratified sampling, and per-facet top-$b$.

Sampling covers more facets and pays for it in accuracy: stratified
sampling covers every facet by construction and is more accurate than
the global list at diffuse temperatures, while at sharp ones the
ordering reverses, because the answer is dominated by the best-matching
items and the global list's bias aligns with the query even while it is
missing facets.

\emph{Per-facet top-$b$ is the strong opponent.} Spending the same
total budget within each facet answers all of them and, from $k=1000$
upward, is also more accurate. On Amazon at $\eps=0.02$ and $k=1000$ it
reaches full coverage against 64\%, a conditional MAE of $0.030$
against $0.092$, and identifies the exact answer's top facet on 73\% of
queries against 8.5\%. Equal allocation beats a size-proportional split
throughout, which starves the small facets that are hard in the first
place. Three things qualify this. At $k=100$ the ordering on values
reverses (0.154 against 0.101 on Amazon), so full coverage is bought
with accuracy when the budget is thin; at the diffuse setting
stratified sampling has the lower error on all three corpora; and full
coverage moves rather than removes the hardest cases, since on
StackExchange at $\eps=0.02$ per-facet top-$b$ has the lower average
error (1.02 against 1.24) but the \emph{larger} worst facet (20.1
against 16.8), having to answer the thin facets the global list
dropped. At every budget it reports no residual: on Amazon its worst
facet averaged $0.17$ and reached $0.62$, with nothing in the method
saying which facet or by how much. The experiments thus separate two failures a single global
list conflates: group-aware retrieval settles \emph{which facets are
represented}, and \S\ref{sec:planner} addresses \emph{how far a
truncated per-facet aggregate may still sit from its exact value}.
Differences discussed
here are significant under a paired Wilcoxon test with Holm correction
($p<10^{-3}$); Table~\ref{tab:baselines} records the intermediate
temperatures where the methods cross over.

\begin{figure}[t]
  \centering
  \includegraphics[width=\columnwidth]{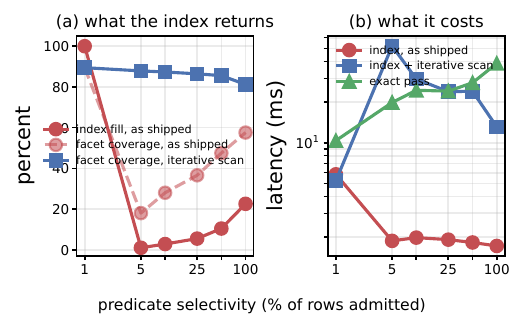}
  \Description{Chart comparing a filtered pgvector HNSW index scan with an
  exact pass on IMDb at k = 1000 as the predicate becomes more selective. It
  shows the rows returned and facets covered by the index as shipped and with
  iterative scan enabled, and the latency of each route against the exact
  pass.}
  \caption{The filtered-index route against the exact pass as the
  predicate tightens (IMDb, pgvector HNSW, $k=1000$). As shipped, the
  index returns a small fraction of the rows it was asked for once a
  predicate is applied, and loses facets accordingly. Turning on the
  vendor's iterative index scan recovers the facets; whether it is then
  cheaper than the exact pass depends on the selectivity, and in the
  middle of the range it is not.}
  \label{fig:cost}
\end{figure}
\subsection{Robustness of the finding}\label{sec:robust}
Three explanations would make the coverage result an artefact rather
than a property of retrieval, and all three are testable.

\emph{The query's own item could be the artefact.} Each default query
is the opening sentence of a corpus item that remains in the corpus,
and its similarity to that item is $1.000$ at the median, so every
query has one guaranteed perfect match that might concentrate the
retrieved set on that item's facet. Removing the source row changes
coverage by at most $0.23$ percentage points at any $k$ on any corpus,
and removing every admitted row scoring above $0.9$ changes it by at
most the same.

\emph{The queries could be the artefact.} The default workload is
synthesised from the corpus under test, which could favour items whose
text resembles others in the same facet. Repeating the Amazon study
with 200 real user search queries from a public product-search
benchmark gives the same trajectory: 12\% coverage at $k=10$ against
10\%, 80\% against 64\% at $k=1000$, and 99\% against 95\% at
$k=10{,}000$. Real queries are broader and reach a given coverage at
slightly smaller $k$, which makes the comparison conservative rather
than favourable to us.

\emph{The encoder could be the artefact.} A different architecture and
dimensionality changes coverage by at most 1.7 percentage points at any
$k$ (17.7\% against 17.2\% at $k=10$; 99.4\% against 99.2\% at
$k=10{,}000$), leaves the facet-ordering correlation unchanged to two
decimals, and preserves the temperature crossover of
Table~\ref{tab:baselines} to within 0.03 MAE (compared by where the
crossover falls, since the score distributions differ).

\emph{The geometry could be the artifact.} Both encoders share an
embedding geometry, so we also measure BM25 and their reciprocal-rank
fusion on 300K admitted Amazon rows. All three concentrate: at $k=100$
the shortfall against the uniform reference is 33 percentage points for
BM25, 45 for the hybrid and 58 for the dense encoder. Losing a third of
the facets relative to a random draw is not a property of embedding
space, though the effect is strongest there, the regime these pipelines
run in.

\subsection{RQ2: what does the exact answer cost?}\label{sec:cost}
One exact pass costs 40.8\,ms on 1.35M admitted Amazon items with
single-precision keys (70.6\,ms in double), 20.5\,ms on StackExchange
and 9.6\,ms on IMDb, agreeing with a double-precision reference to
$10^{-14}$ (double) and $10^{-7}$ (single); independent warm runs agree
to within 8\%.

\emph{Against SQL.} We compare against three forms over \sqlRows{}
admitted rows: the naive expression, the standard max-shifted rewrite a
SQL author who knows the log-sum-exp trick would write, and a guarded
variant. The
textbook remedy is not sufficient in PostgreSQL: its \texttt{float8}
\texttt{exp} raises on underflow as well as overflow, so max-shifting
trades an overflow abort at $\eps=10^{-3}$ for an underflow abort, and
the two forms complete on only \sqlPgNaiveOk{}\% and
\sqlPgShiftOk{}\% of queries there. Only an explicitly guarded rewrite
completes at every temperature, at \sqlPgGuard{}\,ms against
\sqlPgNaive{}\,ms for the naive form. DuckDB saturates to infinity
instead, and there the max-shift does repair the query
(\sqlDuckShift{}\,ms against \sqlDuckNaive{}\,ms). Over the same
precomputed similarities the fused single pass is \sqlFused{}\,ms,
6--10 times cheaper than either correct SQL form.

\emph{Against a filtered index.} Figure~\ref{fig:cost} sweeps the
predicate's selectivity, since the behaviour that makes the deployed
route incomplete depends on it. As shipped, the index returns far fewer
rows than requested once a predicate applies: at 5\% selectivity it
returned 1.0\% of the 1000 rows asked for and answered 18\% of the
facets. Enabling the vendor's iterative index scan recovers coverage to
81--89\% across the sweep, and its cost relative to the exact pass then
depends on where the predicate sits: $2.6\times$ the exact pass at 5\%,
roughly at par between 10\% and 50\%, and $0.34\times$ with no
predicate, where the exact pass reads the entire corpus. A complete
answer is therefore not always cheaper from a scan; what demanding it
does is remove most of the index's advantage, and in a band of
selectivities all of it.

\emph{Why widening the search does not help.} Repeating the sweep on a
second engine and a second index family says something stronger. On
FAISS, neither HNSW nor IVFFlat reaches 99\% facet coverage at any
setting we tried: both plateau at 86--89\%, and that plateau is the
coverage of the \emph{exact} top-$k$ they approximate, 88.4\% at 5\%
selectivity and 86.1\% at 25\%. HNSW at \texttt{efSearch}=12800 pays
631$\times$ the exact pass to buy four tenths of a percentage point
over that ceiling. The limit is the query shape, not the index, which
is why \S\ref{sec:perfacet} changes the retrieval instead.

\emph{What coverage costs to buy with retrieval.} Timed rather than
budget-matched, per-facet top-$b$ lands at the cost of exactness rather
than below it: $1.07$--$1.39\times$ the exact pass from one flat index
per facet, and $1.00$--$1.12\times$ from a scan. It is the same
retrieval that supplies the thresholds \S\ref{sec:planner} certifies
against, which is where its cost is repaid.

\subsection{RQ3: what does staying fresh cost?}
Everything here is the engine's maintained view, created and read
through SQL and written through its write path; state sizes are read
from the engine and times from its accounting of the work spent
updating maintained state. Served from the view, an answer reads in
12.5\,\textmu s on Amazon (parse, plan and read) against 66.7\,ms to
recompute it through the same SQL, a factor of $5.3\times10^{3}$, and
$1.4\times10^{3}$ on StackExchange. An insertion costs the state
0.13--0.15\,\textmu s and an \emph{ordinary} deletion 0.10--0.13\,\textmu s,
four to five orders of magnitude below a recomputation; the whole write call,
which also updates the in-memory base table and locates the deleted row
by scanning its id column, takes 1.2--1.3\,\textmu s per insertion and
0.12--0.67\,ms per deletion. Deleting the item that holds a facet's
anchor re-scores that facet's survivors, $O(n_g d)$: 2.2--5.2\,ms for
facets of 35K--84K rows, which is $2.3$--$19\times$ cheaper than a
recomputation and scales with the facet rather than the corpus, as
\S\ref{sec:maintenance} predicts; the cases are reported separately and
never averaged. The state for the whole Amazon answer is 1320 bytes,
40 per facet (\texttt{size\_of} the engine's group state, which a test
pins), plus the 3\,KiB query vector the view keeps to score deltas.
Ten thousand randomised insertions and deletions leave the SQL answer
within $2\times10^{-14}$ of recomputation.

\emph{With many standing queries.} An edit belongs to one facet, so it
touches $Q$ states rather than $Q\!\times\!G$. With $Q$ views on the
Amazon table an insertion costs the state 0.13\,\textmu s at $Q=1$,
0.91 at $Q=10$, 8.1 at $Q=100$ and 89\,\textmu s at $Q=1000$, so the
per-query share \emph{falls} from 0.13 to 0.08--0.09\,\textmu s, while
the group state grows linearly to 1.3\,MB (and the query vectors to
3.1\,MB). Recomputing all $Q$ answers costs the engine 0.35\,s, 0.94\,s
and 6.9\,s at $Q\le100$, one pass per query; a batched pass that scores
every row against all $Q$ queries at once is cheaper, 125\,ms, 598\,ms
and 3.2\,s, and at $Q=1000$ its $N\!\times\!Q$ score matrix no longer
fits in memory. Against the cheaper baseline, maintenance stays five to
six orders of magnitude cheaper per edit across the range.

\begin{table}[tb]
\caption{What the certified truncation costs, at the tightest and
loosest of the four budgets swept. The answer met the budget on all 200
queries per corpus and dropped no facet, so the other columns are the
informative ones. Every column is a decision the engine made, read
from its execution trace. \emph{decl.}: planner declines, the 1024-row
sketch being unable to resolve the budget. \emph{repaired}: facets
execution re-folded exactly. $k/k^{*}$: candidates proposed against
the smallest number that would have sufficed. \emph{cand.}: share of
admitted rows accumulated. \emph{slack}: bound over realised error.}
\label{tab:planner}
\small
\setlength{\tabcolsep}{4pt}
\begin{tabular}{llcccccc}
\toprule
& \multicolumn{2}{c}{budget $\beta$} & decl. & repaired & & cand. & \\
\cmidrule(lr){2-3}
corpus & \% & abs. & \% & \% & $k/k^{*}$ & \% & slack \\
\midrule
\multirow{2}{*}{IMDb} & 0.5 & 0.045 & 29 & 36 & 3.4 & 3.8 & 11 \\
 & 10.0 & 0.9 & 72 & 17 & 9.0 & 1.2 & 11 \\
\midrule
\multirow{2}{*}{StackExchange} & 0.5 & 44.5 & 42 & 6 & 2.7 & 3.4 & 46 \\
 & 10.0 & 890 & 83 & 0 & 24.5 & 1.2 & 43 \\
\midrule
\multirow{2}{*}{Amazon} & 0.5 & 0.02 & 30 & 36 & 1.0 & 1.9 & 11 \\
 & 10.0 & 0.4 & 84 & 8 & 4.3 & 1.0 & 13 \\
\bottomrule
\end{tabular}
\end{table}

\subsection{RQ4: what does the guarantee cost?}
Every number in this subsection except the last paragraph is a decision
the engine made, read from its execution trace (\S\ref{sec:impl}). A
separate numpy implementation re-derived each of them on every query at
all four sketch sizes, 9{,}600 proposals and 272{,}181 per-facet
decisions ($k_g$, $\delta_g$, range, bound, repair), and disagreed on
none. Across three corpora, four declared budgets and 200 queries each,
the delivered answer satisfied the budget on all 2400 (query, budget)
pairs and dropped no facet. That follows from the theorem and from
verification, so Table~\ref{tab:planner} reports the rest of the
picture.

\emph{Proposal.} The planner declines on 29--84\% of queries, more
often for \emph{looser} budgets. The resolution guard explains the
direction: a loose budget is met within very few sample points, and a
1024-row uniform sample cannot resolve an extreme-value tail from so
few. Sample size is the knob that moves this; over 64, 256, 1024 and
4096 rows the median $k_{\text{plan}}/k_{\text{oracle}}$ falls
monotonically on every corpus, from $41.4$ to $1.93$ on IMDb, $21.9$ to
$1.68$ on StackExchange and $10.5$ to $0.69$ on Amazon. Planning takes
0.24--0.29\,ms against a contracted pass of 44--190\,ms. On Amazon the
ratio falls below one, so the proposal is \emph{optimistic}, reading
fewer candidates than the budget requires; verification is what
recovers the budget there.

\emph{Verification and repair.} Execution re-folded 0.02--36\% of
facets per query, most often on tight budgets and on corpora whose
facets are narrow.

\emph{Slack.} The bound exceeds the realised error by a median factor
of 11--13 (IMDb, Amazon) and 43--47 (StackExchange). The factor is
exactly the facet's value range over $|\mu_R-\mu_O|$
(Equation~\eqref{eq:bound}), and the retained and omitted means differ
by a median 2.2--8.8\% of the range: the omitted rows are not unusual,
which is what makes truncation safe and the worst case far. Knowing
$\mu_R$ after the pass, $\delta_g\max(\mu_R-v_{\min},\,v_{\max}-\mu_R)$
is still deterministic and attained, and tightens the bound to a median
0.61 (IMDb) to 0.95 (Amazon) of Equation~\eqref{eq:bound}; it cannot
remove the rest without information about the unread values. The bound
itself is tight: a synthetic facet with the retained values at
$v_{\min}$ and the omitted at $v_{\max}$ attains it to four decimals at
every $\delta$ we tried.

\emph{Where the time goes.} The engine's stage timings locate the cost
in one term: scoring takes 84--87\% on all three corpora, accumulation
13--16\%, planning and repair under 0.5\% each. Truncation shrinks
accumulation; scoring is the term the pre-execution bound of
\S\ref{sec:planner} removes.

\emph{Paying the certificate before the scan.} This paragraph is an
analysis over exact scores, not an engine measurement: the engine has
no score-ordered per-facet candidate generator. Evaluating the bound
from a per-facet retrieval threshold, rather than from the true omitted
mass after a full pass, certifies the same budgets while reading
0.6--9.3\% of the admitted rows at $\eps=0.02$ when each facet's value
range is kept as a statistic (11--170$\times$ fewer rows scored), and
1.2--24\% with the column's range alone (4--82$\times$), declining no
facet on any corpus at any budget. The threshold bound is
4.3--23$\times$ more conservative than the true omitted mass, which is
what not reading the tail costs, and the reduction narrows as the
temperature diffuses because a diffuse answer does depend on every row.
This is a count of rows, not of milliseconds: the wall-clock version
needs a generator cheaper than the scan it replaces.

\subsection{Could the error bar be had more cheaply?}\label{sec:errorbars}
Two simpler uncertainty estimates need none of
\S\ref{sec:planner}'s machinery; we run both at a matched budget of
1000 rows.

\emph{Bootstrap the truncation.} Per-facet top-$b$ already answers
every facet, so bootstrap its retained rows and read off a 95\%
interval. Coverage is 0.96--1.00 at the sharp setting and 0.47--0.86 at
the diffuse one: calibrated at neither, and the direction it misses
flips with the temperature. The mechanism is in the weights, whose
effective sample size $1/\sum_i p_i^2$ is 1.0--3.6 at $\eps=0.02$; a
resampling interval there describes a sample of size two. A Bayesian
bootstrap, which reweights rather than drops rows, moves the widths and
not the coverage, because resampling the retained set cannot see the
mass truncation removed.

\emph{Sample instead of truncating.} The closest published system
converges by semantic stratified sampling~\cite{hui2026olla}. It
estimates an unweighted aggregate over a semantically admitted set,
whereas our target is a relevance-weighted ratio over every
predicate-admitted row, so running it unchanged would answer a
different statistic. We reproduce its estimator rather than running its
system, retaining its sampling design and replacing the estimator with
the corresponding weighted one. Two changes make the comparison
conservative rather than favourable to us: it is given the true facet
labels rather than made to infer them, and a stratified ratio estimator
rather than a sample-mean interval. It never loses a facet, and at the diffuse setting it
converges properly (0.82--0.83, and 0.94 on Amazon at ten times this
budget). At the sharp settings its interval covers 0.29--0.39 of the
time against a nominal 0.95, and a thirty-fold larger sample does not
repair it: uniform sampling within a stratum rarely draws the few rows
carrying the weight.

Neither substitutes for a bound that holds. Over the same
(query, facet) pairs the nominal 95\% resampling intervals range from
0.00 to 1.00 in empirical coverage, while Equation~\eqref{eq:bound}
held every time, at both temperatures and on all three corpora; at the
sharp settings it is also the narrower of the two on two corpora, by up
to $33\times$.

\section{Related Work}\label{sec:related}

\paragraph{Kernel regression and stable softmax.}
We claim neither the estimator~\cite{nadaraya1964,watson1964} nor the
accumulator~\cite{milakov2018onlinesoftmax,dao2022flashattention}. We
add what a relational setting requires: grouping under exact predicates,
an inverse update with anchor repair, and a per-group error contract.

\paragraph{Aggregation over unstructured text.}
The closest published system is online aggregation for text
analytics~\cite{hui2026olla}: numeric aggregates over embedding-derived
strata, refined progressively by \emph{stratified sampling}. It shares
our problem shape and differs in the estimator, sampling converging on
a value with a probabilistic interval where we weight every admitted
item and bound the weight omitted; \S\ref{sec:errorbars} measures that
difference. A concurrent benchmark for aggregation queries over
text~\cite{zhu2026aggregation} targets entity-level set completeness
rather than aggregate values.

Closest in vocabulary from the data-management side is recent work on
approximate \emph{aggregate} nearest-neighbour queries over learned
representations~\cite{wang2026aqnn}, which combines sampling, nearest
neighbours and an error analysis. The query differs: there the
aggregate is over a query \emph{set} and the target is its nearest
neighbours, whereas here every predicate-admitted row contributes a
positive weight to its own group's aggregate, so there is no candidate
set to bound and the mass not read must be bounded instead.

\paragraph{Approximate query processing.}
Answering an aggregate from part of the data with a confidence interval
from sampling theory is a long
tradition~\cite{hellerstein1997online,agarwal2013blinkdb}. Those systems weight tuples to make a \emph{sample}
statistically efficient rather than to express relevance, and their
guarantee is probabilistic over the value, whereas facet coverage is
not a quantity a confidence interval speaks to. Our contract is a
deterministic per-facet bound, verified at run time, plus coverage
that holds by construction.

\paragraph{Incremental view maintenance.}
Maintaining a grouped aggregate under a stream of deltas is standard
practice~\cite{ahmad2012dbtoaster,mcsherry2013differential}, and
\S\ref{sec:maintenance} is an instance of it. Two things are specific
to this aggregate: its weights depend on a query embedding, so a state
belongs to a standing query and the economics scale with how many are
kept; and its stable form carries a running maximum, which is not
invertible, so removing the last holder of a group's anchor needs a
bounded repair pass that sum-like aggregates do not.

\paragraph{Filtered and hybrid vector search.}
Combining an exact predicate with approximate nearest-neighbour search
is an active systems problem~\cite{zhang2023vbase,patel2024acorn}, and
the behaviour it addresses (an index returning fewer usable items than
requested under a selective filter) is the one that makes the deployed
route incomplete in \S\ref{sec:eval}. Recent measurement
work~\cite{amanbayev2026filtered} shows that engine, index family and
selectivity all move the outcome, which is why we sweep selectivity and
scope our comparison accordingly. This literature improves the
\emph{retrieval} step, not what happens after truncation. Deployed
vector databases expose exactly the two plans we measure. Weaviate's
aggregate over a vector search must be capped by an object limit or a
distance threshold~\cite{weaviate2026aggregate}, i.e.\ it aggregates a
global truncation; Milvus and Qdrant group search results by a field and
return the best few per group~\cite{milvus2026grouping,qdrant2026search},
which is per-facet top-$b$ without the aggregate; Qdrant's facet counts
are unweighted by relevance. None reports the relevance weight a
truncation omitted, which is what Equation~\eqref{eq:bound} adds.

\paragraph{Diversity, fairness, and grouped retrieval.}
Selecting results that spread across aspects or groups is well
studied~\cite{santos2010xquad,zehlike2017fair}, and deployed vector
stores expose grouped retrieval directly. They change \emph{which items
are selected}, as our per-facet top-$b$ baseline does, which repairs
coverage but says nothing about the weight left unselected. Semantic
operator engines (LOTUS~\cite{patel2024lotus},
Palimpzest~\cite{liu2025palimpzest}) and LLM-orchestrated query
systems~\cite{biswal2025tag} make model calls first-class relational
operators; their aggregate is a hierarchical summarisation rather than
a weighted numeric statistic, and their guarantees govern proxy-cascade
decisions rather than the value of an aggregate.

\section{Conclusion}\label{sec:conclusion}

A single global ranked list is a poor physical plan for a per-facet
summary: similar items concentrate in few places, so it looks in fewer
of them than a random draw of the same size. Retrieving per facet fixes
that and fixes nothing else, since a truncated aggregate still reports
a number with no error bar and the error bars available without a bound
are calibrated at neither end of the temperature range.

Treating the aggregate as a database operator closes that gap:
grouping under exact predicates, an inverse update that survives
deletion of a group's anchor, and a measured residual give an
approximation issued against a declared budget, verified, and repaired
where it misses. Evaluated from a retrieval threshold, the same residual
would certify while reading under a tenth of the rows.\label{sec:limits}

\section*{Ethical Considerations}
\paragraph{Erasure.} When a contribution is withdrawn, an aggregate
derived from it should stop reflecting it. The maintained state makes
that a bounded operation rather than a deferred one: the state is
updated in under a microsecond, or a few milliseconds when the item
held its facet's anchor, and we verify that the corrected answer equals
one computed without it, so a withdrawal takes effect at the next read
instead of at the next full recomputation. The operator's scope is the
derived statistic. Erasing the same item from a vector index is a
separate operation with its own literature, and a deployment that owes
complete erasure needs both; keeping the two distinct is precisely what
lets the aggregate be corrected immediately rather than wait on the
index.

\paragraph{Distributional effects of the temperature.} The temperature
decides how sharply weight concentrates, and that decides whose
contributions a reported value reflects: a sharp setting can rest a
facet's value on a few contributors, and a diffuse setting can dilute a
minority signal into a majority mean. The operator is built so that
this is visible rather than hidden. Coverage holds by construction, so
a facet is never silently dropped from an answer; per-facet error is
reported rather than averaged away, so a value resting on thin evidence
can be seen as such; and the declared budget bounds how far any
reported facet mean can sit from the exact one. An application
concerned with minority signal can read the temperature, the coverage
and the per-facet bound together, rather than having to infer any of
them from a single average.

\paragraph{Data.} The corpora are public research datasets of
user-generated content. We use only fields already public in those
releases, do not attempt to identify individuals, and compute
aggregates at the level of a product category or community rather than
a person.

\paragraph{Use of AI assistance.} Generative-AI tools were used for
limited coding assistance in the implementation and experimental
infrastructure. All generated code was reviewed and validated by the
authors; experimental design, baseline selection, analysis and
interpretation were performed by the authors.

\bibliographystyle{ACM-Reference-Format}
\bibliography{references}

\end{document}